# Dimensional and compositional control of coherent transport in direct-bandgap GeSn

*Prateek Kaul* [1,2*], *Jiayuan Zhang,*[1,2], *Jingxuan Sun*[1,2], *Jonas Buchhorn*[1,2], *Jan Karthein*[1,2], *Michael Randle*[3], *Daan Wielens*[4], *Detlev Grützmacher*[1,2], *Chuan Li*[4], *Thomas Schäpers*[1,2,5*], *Dan Buca* [1*]

[1]Peter Grünberg Institute – 9 (PGI-9), Forschungzentrum Jülich, Jülich 52425, Germany

[2]JARA-Fundamentals of Future Information Technology, Jülich-Aachen Research Alliance, Forschungszentrum Jülich and RWTH Aachen University, 52425 Jülich, Germany

[3]NTT Basic Research Laboratories, NTT Corporation, Atsugi, Japan

[4]$MESA^+$ Institute for Nanotechnology, University of Twente, 7522 NB Enschede, Netherlands

[5]Department of Material Science, Tohoku University, Aobayama 2, Aoba-ku, Sendai, 980-8579 Japan

*corresponding authors: p.kaul@fz-juelich.de, d.m.buca@fz-juelich.de, th.schaepers@fz-juelich.de

**Abstract:**

GeSn is emerging as a key group-IV semiconductor for future electronic, photonic, and quantum technologies due to its highly tunable band structure and compatibility with Si manufacturing. In heavily phosphorus-doped GeSn, quantum transport is governed by a minority population of high-mobility Γ-electrons, while conventional Hall measurements are dominated by a dense reservoir of low-mobility L-electrons. Here, we investigate the evolution of electron transport under dimensional scaling, distinguishing Landau quantization of Γ-electrons from phase-coherent interference in the multivalley electronic system. Vertical scaling preserves the Landau quantization of Γ-electrons, while angle-dependent magnetotransport establishes its three-dimensional origin. Lateral confinement further demonstrates that Γ-electron Shubnikov–de Haas oscillations persist as device dimensions approach the electronic phase-coherence length. Weak-localization signatures across the investigated structures confirm the persistence of phase-coherent transport. In high-Sn content nanowires, residual parallel conduction through the p-type GeSn buffer limits the visibility of universal conductance fluctuations, rather than the disappearance of phase coherence. In the investigated heterostructures with lower Sn concentration, reduced buffer conduction enables the observation of universal conductance fluctuations, with phase-coherence lengths of 100–200 nm. These results demonstrate how dimensional scaling and competing transport channels govern the accessibility of distinct quantum-transport phenomena in GeSn, providing insights for the development of future group-IV mesoscopic and quantum devices.

## 1. Introduction

Quantum transport is often limited by the presence of competing transport channels which contribute to decoherence. In multichannel semiconductors, it is especially difficult to determine whether the transition from bulk classical transport to observing mesoscopic transport is fundamentally limited by decoherence processes or by the inability to isolate the coherent channel[1–3]. Distinguishing between these two limits is important in designing devices for mesoscopic electronics, spintronics, and quantum computing applications where phase coherence must be preserved. Direct-bandgap GeSn alloys fall into the category of multi-channel semiconductors as the alloy stoichiometry directly controls the competition between the light-mass Γ-valley electrons[4] and the heavy-mass L-valley electrons within a single silicon-compatible semiconductor platform. Increasing the Sn concentration, shifts the conduction-band minimum from the L- valley toward the Γ- valley[4], thereby promoting the emergence of a high-mobility Γ-electron transport channel. At sufficiently high Sn concentrations, this transformation drives GeSn from an indirect- to a direct-bandgap semiconductor, enabling monolithically integrated group-IV lasers[5–8], and high-performance electronic devices[9–11] on silicon.

Γ-electrons possess a substantially lower effective mass than their L-valley counterparts and are therefore expected to exhibit higher mobility, longer mean free paths, and more favorable conditions for phase-coherent transport[9,11], which makes them attractive for mesoscopic transport, spintronic architectures, and emerging quantum-device concepts based on nanoscale structures such as spin transistors[12,13] and nanowire-based quantum dots[14,15]. GeSn alloys extend the group-IV quantum-material landscape beyond the X-valley electrons of silicon[16] and the heavy-hole states exploited in germanium[17] by introducing a new conduction-band valley whose occupation can be tailored through alloy stoichiometry.

Recent low-temperature magnetotransport studies of heavily phosphorus-doped direct-bandgap GeSn have revealed an important challenge in interpreting multivalley transport[18]. Conventional Hall measurements are dominated by a dense reservoir of low-mobility L-valley electrons, whereas Shubnikov–de Haas (SdH) oscillations selectively probe a much smaller population of high-mobility Γ-electrons. This separation shows that Landau quantized Γ-electron transport survives within a complex multivalley system, but also reveals how readily its experimental signature can be obscured by competing transport channels. Therefore, for future quantum devices on this platform, it is critical to address the evolution of Γ-electron transport as the device dimensions approach the nanoscale.

In this work, low-temperature magnetotransport measurements are employed to investigate Landau quantized transport (SdH oscillations) and phase coherence (localization effects) in GeSn nanostructures. Starting from heavily phosphorus-doped GeSn layers with high Sn concentrations, vertical and lateral confinement are used to characterize the evolution of these distinct quantum-transport phenomena. Vertical scaling preserves Landau quantization of Γ-electrons and enables angle-dependent measurements that establish the three-dimensional nature of their Fermi surface. Γ-electron quantum oscillations further persist in GeSn nanowires down to dimensions of 200 nm, demonstrating the robustness of this transport channel under lateral confinement. Weak-localization corrections remain observable across the investigated compositions and geometries, while nano-Hall-bar devices fabricated from the lower-Sn heterostructure exhibit universal conductance fluctuations (UCFs), providing direct evidence of mesoscopic interference and allowing the phase-coherence length and associated dephasing mechanisms to be investigated. The results demonstrate how dimensional scaling, composition and competing transport channels influence Landau quantization and mesoscopic interference in GeSn nanostructures.

## 2. Material Characterization and Device Fabrication

Three direct-bandgap n-type GeSn/GeSn/Ge heterostructure series were investigated. The primary heterostructures, containing 12 and 14 at.% Sn, lie well within the direct-bandgap regime, where the Γ valley is located approximately 80–100 meV below the L valley[5]. Combined with heavy phosphorus doping ($3$-$4 \times 10^{19}$ $cm^{-3}$), this large Γ-L energy separation generates a distinct high-mobility Γ-electron transport channel whose signatures can be isolated from the dominant L-valley contribution through SdH oscillations, making these heterostructures sufficient for investigating $\Gamma$-electron transport. The high crystalline quality of the layers is confirmed by the high-resolution transmission electron microscopy (HR-TEM) image shown in Fig. 1a.

A third heterostructure containing 8.5 at.% Sn was grown with the same layer design and phosphorus doping profile as the 12–14 at.% Sn heterostructures. This lower-Sn concentration heterostructure was investigated to access mesoscopic intereference effects. At this composition, the reduced $\Gamma$–L energy separation (~20 meV) lowers the relative $\Gamma$-valley occupation while simultaneously reducing the concentration of vacancy-related acceptor defects[19], thereby suppressing the residual p-type GeSn buffer conductivity[5,6] and improving isolation of the n-type transport channel. This combination allows the effects of alloy stoichiometry on coherent and mesoscopic transport to be explored while preserving the direct-bandgap character of the GeSn heterostructure. Detailed growth procedures, structural characterization, carrier profiles, and band-structure calculations have been reported previously[18,20,21]. The relevant material parameters are summarized in Section S1 of Supporting Information (SI).

To investigate coherent transport under dimensional scaling, three complementary device structures were fabricated: (i) microscopic Hall bars on 25 nm n-GeSn layers, (ii) laterally confined GeSn nanowires fabricated from the 12 at.% Sn heterostructure, and (iii) nano-Hall bars fabricated from the 8.5 at.% Sn heterostructure. These architectures provide access to vertically confined electron transport, laterally confined $\Gamma$-electron transport, and mesoscopic quantum interference.

Devices were fabricated using standard silicon-compatible micro- and nanofabrication processes[18,22]. Details are provided in Section S2 of SI. Representative scanning electron microscopy (SEM) images are shown in Fig. 1b–d, illustrating the fabricated nanowire and nano-Hall-bar structures. The tilted-view SEM image further confirms conformal Ti/Al metallization along the nanowire sidewalls, ensuring reliable electrical contact to the confined transport channel.

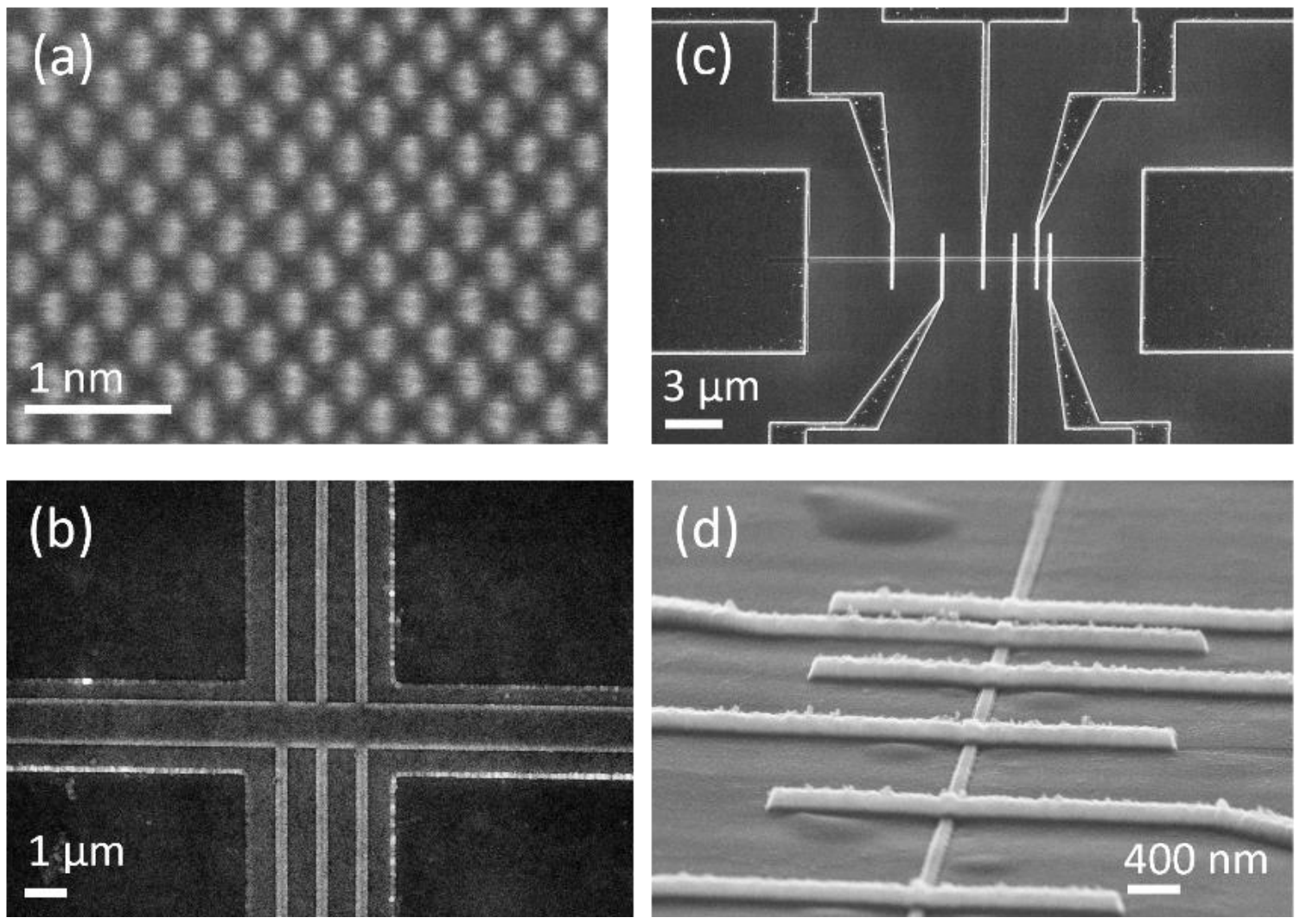

**Figure 1: Material characterization and device geometry.** (a) Cross-sectional HR-TEM image of the GeSn region in the GeSn:P/GeSn heterostructure. (b) Nano-Hall-bar mesa. (c) GeSn nanowire device. (d) Tilted-view SEM image of a nanowire showing conformal sidewall metallization.

## 3. Results and Discussion

Low-temperature magnetotransport measurements were performed on all device structures. Vertically thinned Hall bars were characterized down to 2 K using an AC excitation current of 10 μA, whereas the nanowire and nano-Hall-bar devices were measured down to 1.6 K using an excitation current of 100 nA. Longitudinal and Hall resistances ($R_{xx}$ and $R_{xy}$) were extracted from the measured voltages using standard lock-in techniques.

Previous magnetotransport studies on heavily phosphorus-doped direct-bandgap GeSn layers established that low-temperature transport is intrinsically multivalley, with conventional Hall measurements dominated by a dense reservoir of low-mobility L-valley electrons, whereas SdH oscillations selectively probe a minority population of high-mobility Γ-electrons[18]. These measurements established Landau quantized Γ-electron transport in planar heterostructures and quantified its characteristic transport parameters, including effective masses in the range of 0.034-0.061 times the free electron mass ($m_0$), quantum mobilities approaching 2000 $cm^2$ $V^{-1} \cdot s^{-1}$, and phase-coherence lengths of up to ~150 nm at 2 K. The following sections investigate how Γ-electron transport and phase coherence evolves as the channel undergoes vertical and lateral confinement.

## 3.1. Persistence of the Γ-electron transport channel under vertical scaling

Vertical scaling to reduced layer thicknesses represents the first step toward realizing confined Γ-electron device architectures for future quantum technologies. The key question is therefore whether reducing the active GeSn layer thickness perturbs the intrinsic Γ-electron transport channel. To address this, the active GeSn layer was reduced from 50 to 25 nm while preserving the heterostructure composition and doping profile.

Despite the twofold reduction in thickness, the longitudinal and Hall resistances remain essentially unchanged (Figs. SI-1a,b). Well-resolved SdH oscillations persist after thinning and exhibit a larger number of oscillation periods than the previously reported 50 nm heterostructure (Fig. 2a). The oscillation frequency of 24.8 T corresponds to a Γ-electron concentration of approximately $3 \times 10^{17}$ $cm^{-3}$, compared with $8 \times 10^{16}$ $cm^{-3}$ for the as-grown heterostructure[18]. Although the origin of this moderate increase cannot be determined unambiguously from the present measurements, a possible explanation is attributed to reduced p-type buffer density in this particular sample, which leads to an increased n-type carrier concentration. The higher Γ-electron concentration naturally accounts for the larger number of resolved oscillation periods.

The Γ-electron character of the transport channel is further examined through the temperature dependence of the SdH oscillation amplitudes. Analysis using the thermal damping term of the Dingle formalism (Fig. 2b)[23] yields an average effective mass of 0.061 $m_0$, identical within experimental uncertainty to that reported for the as-grown heterostructure[18] and significantly smaller than the expected L-valley effective mass (~0.08 $m_0$). Field-dependent damping (Fig. 2c) gives a quantum scattering time of $\tau_q$ ~ 11 ps (SI-Eq 2), corresponding to a quantum mobility of $(3500 \pm 600)$ $cm^2$ $V^{-1} \cdot s^{-1}$. The quantum scattering time is an average time an electron stays coherently in a given quantum state, and all scattering events contribute to it with equal weight. Vertically thinned 12 at.% Sn heterostructures also exhibit persistent SdH oscillations (Fig. SI-1d), with comparable effective masses and quantum mobilities, demonstrating that vertical scaling preserves the Landau quantization of the Γ-electron transport channel across independently grown direct-bandgap GeSn heterostructures.

The multivalley transport picture of both Γ- and L-valley contributing to the overall transport also remains unchanged after vertical scaling. Combining the SdH-derived Γ-electron parameters with a two-channel analysis of the Hall response (Fig. SI-1c) yields an L-valley carrier concentration of $4 \times 10^{19}$ $cm^{-3}$ and a mobility of 248 $cm^2$ $V^{-1} \cdot s^{-1}$, consistent with previous reports of multivalley transport in high-Sn GeSn. Although both the Γ- and L-electron concentrations are somewhat higher than those reported previously, these quantitative differences do not alter the underlying transport mechanism. Weak-localization analysis using the Hikami–Larkin–Nagaoka (HLN) formalism[24] yields an electronic phase-coherence length of approximately 250 nm at 2 K (Fig. 2d) for both Sn concentrations, compared with ~150 nm reported for the as-grown heterostructure. Consistent with the higher electron concentration established above, the resulting stronger weak-localization signal enables a more robust determination of the phase-coherence length (fitting in Figs. SI-1e,f).

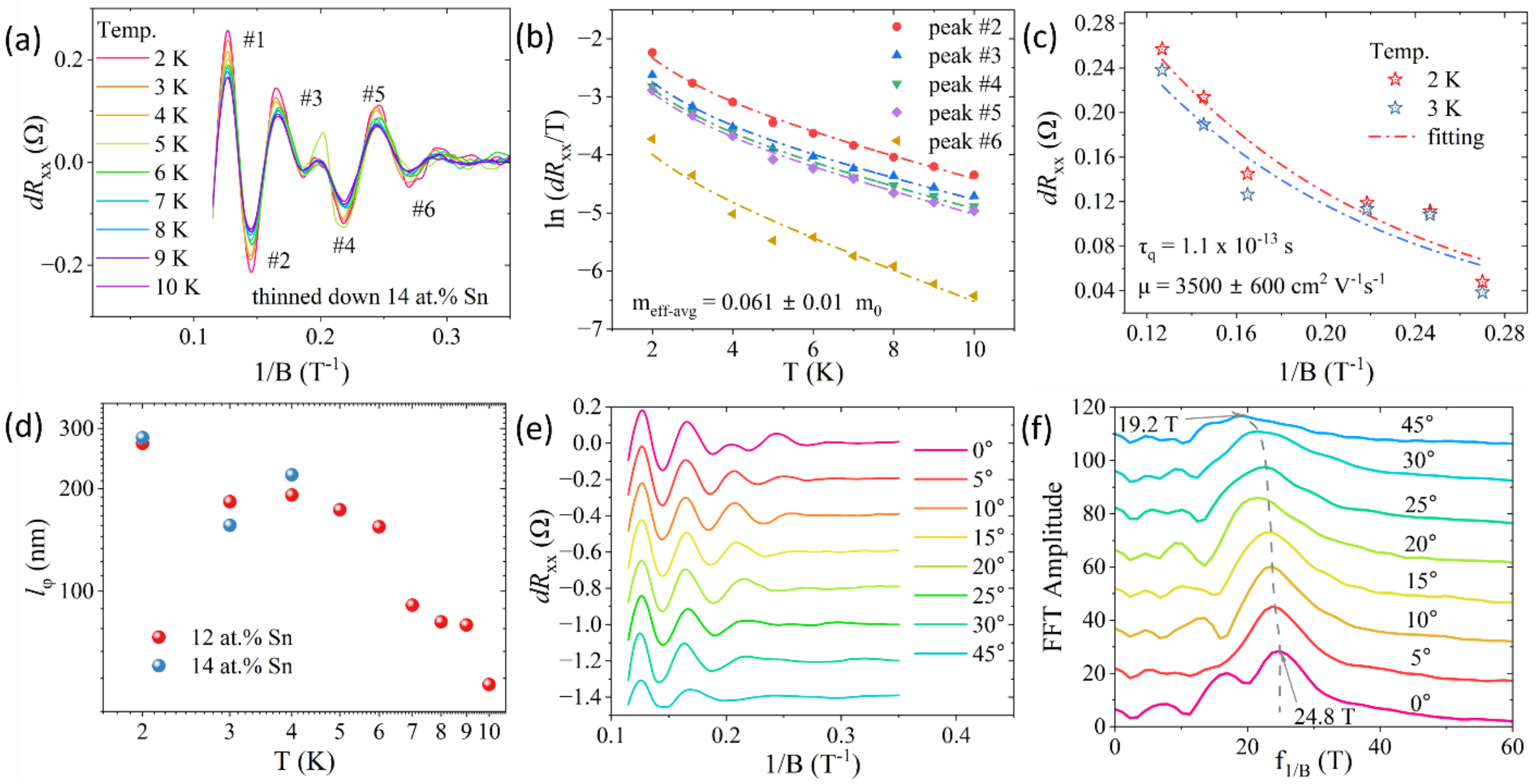

**Figure 2. Enhanced Γ-electron transport in vertically thinned $Ge_{0.86}Sn_{0.14}$.** (a) Temperature-dependent Shubnikov–de Haas (SdH) oscillations as a function of inverse magnetic field. (b) Effective mass extracted from the temperature dependence of the oscillation amplitude using Dingle analysis. (c) Quantum scattering time and quantum mobility obtained from the field-dependent damping of the SdH oscillations. (d) Coherence lengths extracted from the HLN-fitting of WL for the thinned down 12 and 14 at.% samples as a function of temperature. (e) Angle-dependent SdH oscillations measured at 5 K for different magnetic-field orientations (0°: out-of-plane); curves are vertically offset for clarity. (f) Corresponding FFT spectra showing only a weak angular dependence of the oscillation frequency, consistent with a three-dimensional Γ-electron Fermi surface.

## 3.2. Angle-Dependent Magnetotransport: Three-Dimensional Γ-Electron Landau Quantization

The enhanced SdH oscillations enable direct experimental determination of the dimensionality of the Landau-quantized Γ-electron transport channel through angle-dependent magnetotransport measurements. As the magnetic-field orientation is varied, the oscillation amplitudes gradually decrease owing to the modified Landau quantization under tilted magnetic fields, whereas the positions of the oscillation extrema remain nearly unchanged (Fig. 2e). The FFT analysis (Fig. 2f) reveals that the oscillation frequency decreases from 24.8 T at 0° to 19.2 T at 45° corresponding to a ratio of 0.77. This behaviour is opposite to the characteristic $1/\cos \theta$ increase expected for a two-dimensional electron system[25], which would yield a ratio of 1.41 at 45°, thereby ruling out an interface-confined transport channel. Instead, the weak angular dependence demonstrates that the Landau quantization of the Γ-electron transport channel originates from a weakly anisotropic three-dimensional Fermi surface[26,27], consistent with the bulk Γ-electron electronic structure expected for direct-bandgap GeSn. Further details regarding the analysis of thinned layers are provided in Section S3 of SI. The angle-dependent magnetotransport measurements establish that the Landau quantization of Γ-electrons in direct-bandgap GeSn originates from a three-dimensional Fermi surface which survives vertical scaling and forms the basis for examining lateral confinement and mesoscopic scaling next.

### 3.3. Persistence of coherent Γ-electron Landau quantization under lateral confinement

To determine whether the Γ-electron channel retains its Landau quantization under lateral confinement, $Ge_{0.88}Sn_{0.12}$ nanowires with widths of 200 - 400 nm were fabricated from the corresponding heterostructure. At these dimensions, phase-coherent transport is expected to evolve toward the mesoscopic regime as coherence lengths become comparable to device dimensions, where quantum interference contributes directly to electrical conductance[14,28–30]. Owing to the nanowire geometry and the practical limitations of fabricating Hall probes at these dimensions, only longitudinal magnetoresistance measurements were performed (device in Fig. 1c,d).

Representative magnetoresistance data obtained from a 300-nm-wide nanowire with a 500 nm contact spacing are shown in Fig. 3a. Pronounced modulations are superimposed on the weak-localization correction around zero magnetic field. The oscillatory component, obtained after subtraction of the smooth magnetoresistance background (Fig. 3b), increases systematically with magnetic field and exhibits clear periodicity in inverse magnetic field (Fig. 3c), demonstrating that the observed oscillations originate from Landau quantization and therefore correspond to SdH oscillations rather than universal conductance fluctuations. The oscillation frequency of 16.2 T corresponds to a $\Gamma$-electron concentration of approximately $8 \times 10^{16}$ $cm^{-3}$, consistent with the low-density $\Gamma$-electron transport channel established in the previous sections. Even as the lateral dimensions approach the phase-coherence length, well-defined SdH oscillations persist, indicating that Landau quantization of $\Gamma$-electrons remains intact under lateral confinement.

The extracted quantum transport parameters further confirm this robustness. Analysis of the field-dependent damping of the SdH oscillations (Fig. 3d) yields quantum scattering times of approximately 0.25–0.28 ps at 1.6 K, corresponding to quantum mobilities approaching 3000 $cm^2$ $V^{-1}$ $s^{-1}$, comparable to those obtained for the vertically scaled heterostructures. Hikami–Larkin–Nagaoka analysis of the weak-localization correction yields a phase-coherence length of approximately 325 nm at 1.6 K, highlighting values comparable to the nanowire dimensions which hints that the electronic transport approaches a quasi-1D regime. Similar SdH oscillations are observed for increased contact spacings (Fig. SI-2b,c) and in 200 nm wide nanowires (Fig. SI-2d,e), confirming that this behaviour is reproducible across independently fabricated nanostructures. The fitting curves for WL using both the HLN model and also the 1D formalism[31,32] are presented in Fig. SI-3, where the 1D model yields a smaller value of coherence length of 90-130 nm for the two nanowire devices. This observation indicates possible overlap of 2D and 1D phase-coherent transport. The key features of coherent transport, Landau quantization, high quantum mobility, and long phase-coherence lengths are preserved even under nanoscale confinement. The absence of universal conductance fluctuations, despite the quasi-1D phase-coherence, points to additional mechanisms obscuring the mesoscopic fluctuations.

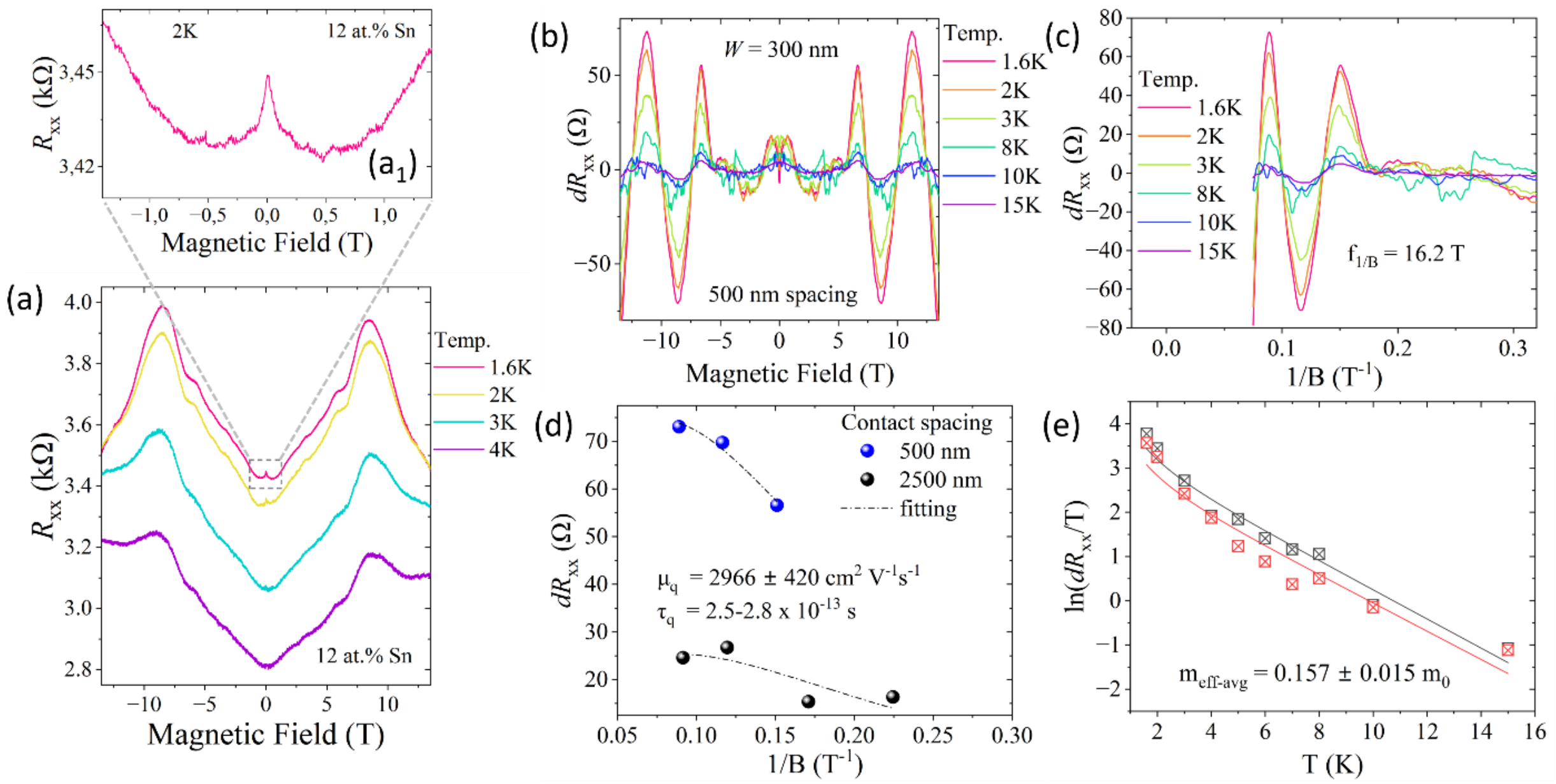

**Figure 3. Persistence of Γ-electron SdH oscillations under lateral confinement in $Ge_{0.88}Sn_{0.12}$ nanowires. (**a) Longitudinal resistance $R_{xx}$ as a function of magnetic field for a 300 nm wide nanowire. ($a_1$) Zoomed in resistance curve at 2 K to highlight WL. (b) Oscillatory resistance component $dR_{xx}$ at different temperatures. (c) $dR_{xx}$ plotted versus inverse magnetic field; the oscillation frequency obtained from FFT analysis is indicated. (d) Quantum scattering time and corresponding quantum mobility extracted from the field-dependent damping of the oscillation amplitudes for different contact spacings at 1.6 K. (e) Effective mass extracted from the temperature dependence of the oscillation amplitudes.

## 3.4. Parallel transport limiting access to further mesoscopic effects

The limiting factor to observing conductance fluctuations is the residual p-type buffer conduction, which increases systematically with Sn content (Fig. SI-2a), consistent with the higher concentration of vacancy-related acceptor defects in high-Sn concentration GeSn.[5,6,19] As the conductance of the GeSn buffer approaches that of the nanowire devices (Fig. SI-2a), it contributes significantly to the measured transport. This competing transport channel influences the two quantum signatures differently. Shubnikov-de Haas oscillations originate from Landau quantization[23] within the Γ-electron channel and therefore remain observable because the buffer contribution primarily adds a smooth background to the magnetoresistance. Universal conductance fluctuations, in contrast, arise from phase-coherent interference of all electrons and scale with the fractional contribution of the coherent electronic channel to the total conductance[28,29]. Consequently, residual buffer conduction strongly suppresses the observable UCF amplitude while leaving the SdH oscillations largely intact.

Additional evidence supporting this interpretation is provided by the apparent enhancement of the effective mass extracted from the temperature dependence of the SdH oscillation amplitudes. Analysis using the Dingle formalism (Fig. 3e) yields an apparent effective mass of 0.157 $m_0$, substantially larger than the 0.034 - 0.061 $m_0$ obtained for the planar heterostructures. Because the nanowire width (~300 nm) greatly exceeds both the characteristic dimensions required for quantum-confinement-induced effective-mass enhancement[33] and the Γ-electron Larmor radius (~15 nm)[34], this increase is unlikely to originate from lateral confinement. Instead, the larger fitted effective mass is consistent with additional temperature-dependent damping arising from the residual buffer contribution, whose relative influence increases with temperature (Fig. SI-2a). Under these conditions, the standard Dingle analysis no longer isolates the intrinsic thermal damping of the coherent Γ-electron channel, leading to an apparent increase in the extracted effective mass. A similar apparent effective mass of 0.166 $m_0$ is obtained for the 200 nm nanowire (Fig. SI-2f), providing further support for this interpretation. In the absence of Hall measurements, however, the individual temperature-dependent contributions cannot be quantitatively separated for the present nanowire geometry. The absence of observable UCF is therefore consistent with incomplete isolation of the electron transport channel rather than the disappearance of phase coherence. This conclusion directly motivates the complementary strategy explored in the following section: Sn concentration reduction to suppress the competing buffer conduction and reveal the mesoscopic quantum-interference regime.

### 3.5. Compositional control reveals mesoscopic quantum interference

Reducing the Sn content modifies the concentration of vacancy-related acceptor defects, thereby lowering the residual p-type conductivity of the buffer and improving isolation of the n-type transport channel. The Sn concentration was reduced to 8.5 at.% while preserving the direct-bandgap character of GeSn. The reduced p-type conductivity is confirmed by the buffer conductance (Fig. SI-2a) and electrochemical capacitance-voltage measurements (SI-S1). A 1 μm wide Hall-bar geometry was used to retain Hall functionality while maintaining lateral dimensions comparable to the electron phase-coherence length.

The longitudinal resistance exhibits a pronounced weak-localization correction around zero magnetic field together with weak but reproducible aperiodic resistance modulations that become increasingly pronounced at lower temperatures (Fig. 4a). Unlike the SdH oscillations observed in the high-Sn heterostructures, these fluctuations do not increase systematically with magnetic field and remain distributed across the entire field range, already indicating a mesoscopic interference origin rather than Landau quantization. The Hall resistance remains linear throughout the investigated magnetic-field range and exhibits the negative slope characteristic of n-type conduction (Fig. 4b), indicating that transport is dominated by a single electron channel, consistent with conduction primarily through the L valley at the reduced Sn content. Simultaneous analysis of the longitudinal and Hall resistances yields an electron concentration of approximately $10^{19}$ $cm^{-3}$ and a mobility of approximately 50 $cm^2$ $V^{-1}$ $s^{-1}$ (Fig. SI-4d), in good agreement with previous magnetotransport studies[18]. The reduced mobility is consistent with increasing contributions from disorder, boundary scattering, and fabrication-induced imperfections as the device dimensions approach the nanoscale[35].

To establish the origin of the resistance modulations, the magnetoresistance data were converted into magnetoconductance (SI-Eq. 4). The resulting traces (Fig. 4c) reveal reproducible conductance fluctuations superimposed on the weak-localization background, whose amplitudes decrease systematically with increasing temperature, consistent with progressive loss of phase coherence. After subtraction of the smooth background contribution, the fluctuation pattern becomes clearly resolved (Fig. 4d). Unlike SdH oscillations, these fluctuations exhibit no periodicity in inverse magnetic field (1/B). Instead, their reproducibility together with their characteristic temperature dependence identify them as UCFs arising from mesoscopic quantum interference[28–30].

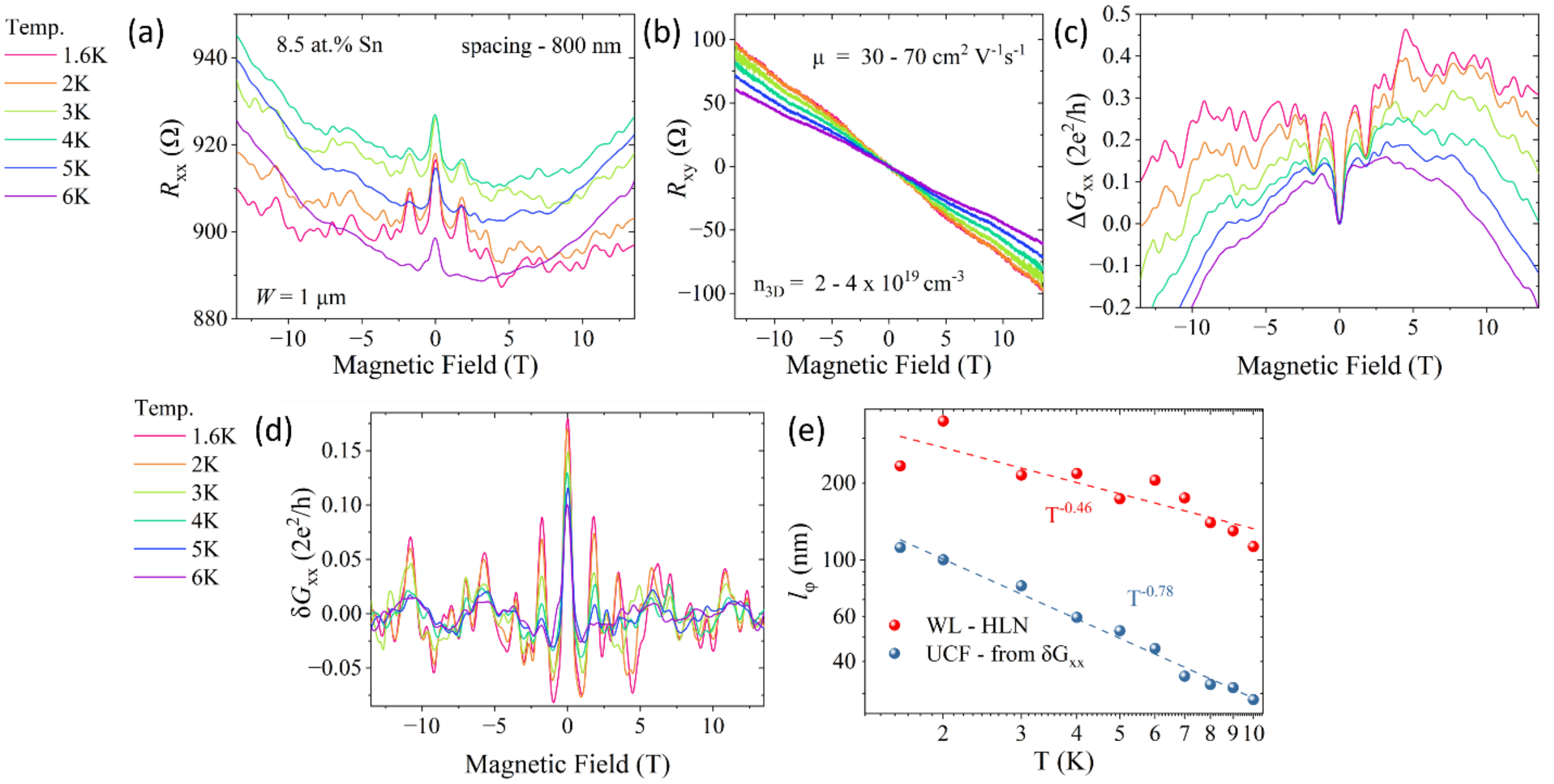

**Figure 4. Universal conductance fluctuations (UCF) in n-GeSn Hall bars.** (a) Longitudinal resistance ($R_{xx}$) and (b) Hall resistance, $R_{xy}$, as a function of magnetic field for a Hall bar fabricated from the 8.5 at.% Sn heterostructure. (c) Magnetoconductance, $\Delta G_{xx}$, measured at different temperatures, showing

conductance fluctuations superimposed on the weak-localization background. (d) Background-subtracted, $\delta G_{xx}$, revealing a reproducible UCF pattern. (e) Phase-coherence length, $l_\varphi$ as a function of temperature extracted from WL and UCF analyses.

## 3.6. Mesoscopic quantum interference and dephasing mechanisms

Phase coherence was determined independently from weak-localization analysis using the HLN formalism[24] and analysis of the root-mean-square UCF amplitude ($\delta G_{rms}$)[28,29,36]. The resulting phase-coherence lengths are shown in Fig. 4e, and the corresponding analysis procedures are presented in Figs. SI-4a,b.

The weak-localization correction is analysed within the quasi-two-dimensional HLN formalism because the phase-coherence length exceeds the active-layer thickness but remains smaller than the device width ($W > l_\varphi > t$, where $W$ is the device width and $t$ the thickness of the n-type GeSn layer). The analysis yields phase-coherence lengths approaching 200 nm at 1.6 K, following an approximate $l_\varphi \sim T^{-0.5}$ dependence, consistent with electron–electron interactions being the dominant low-temperature dephasing mechanism.[37]

Analysis of the UCF amplitudes yields systematically shorter phase-coherence lengths of approximately 100 nm at low temperature. The difference is expected because weak localization probes ensemble-averaged interference corrections, whereas UCF originate from sample-specific interference trajectories and are therefore more sensitive to the microscopic disorder potential[38–40]. The estimated electron mean free path of only ~2 nm (Fig. SI-4d) places the nano-Hall bars well within the disordered transport regime, where quantitative differences between coherence lengths extracted from weak localization and UCF are expected. The conductance fluctuations are also analyzed using the auto-correlation function method[30,41] which also yields values of approximately 100 nm (Fig. SI-4c), showing the two UCF relevant analyses result in similar values.

Although WL and UCF probe different interference phenomena, both yield phase-coherence lengths in the range of 100–200 nm, confirming that the fabricated device dimensions are well matched to the characteristic length scale governing coherent transport. These coherence lengths are comparable to those reported for established group-IV and III–V mesoscopic semiconductor systems under similar experimental conditions[14,40,42], confirming that coherent transport in GeSn occurs on technologically relevant length scales while uniquely benefiting from independently tunable alloy stoichiometry and valley occupation.

The UCF-derived coherence lengths exhibit a stronger apparent temperature dependence of approximately $T^{-0.78}$, distinct from the $T^{-0.5}$ behaviour obtained from weak localization. In addition to electron–electron interactions, thermal averaging and electron–phonon interactions likely contribute to the suppression of the conductance fluctuations[36,43]. This interpretation is consistent with the experimental observation that the conductance fluctuations become difficult to resolve above approximately 6 K, whereas the weak-localization correction remains clearly observable up to 10 K. The different temperature windows over which UCF and weak localization remain observable further support the conclusion that the two probes weight distinct coherence-limiting processes.

Similar conductance fluctuations and comparable phase-coherence lengths are obtained from independently fabricated nano-Hall-bar devices (Fig. SI-4e,f), confirming that the observed mesoscopic transport behaviour is reproducible in the investigated GeSn heterostructures. Complete details of the UCF analysis are provided in Section SI-S6.

# 4. Conclusion

Electron transport in heavily phosphorus-doped GeSn heterostructures has been investigated through systematic dimensional scaling from planar layers to nanowires and nano-Hall bars. Vertical thickness scaling is found to preserve the visibility of Γ-electron Shubnikov–de Haas oscillations, and enables angle-dependent magneto-transport measurements that establish the three-dimensional nature of the Landau quantized Γ-electron transport channel. The persistence of Landau quantization in nanowires further demonstrates that Γ-electron transport remains robust under lateral confinement, even as the device dimensions approach the phase-coherence length. In the high-Sn nanowires, however, universal conductance fluctuations are suppressed by residual parallel conduction through the p-type GeSn buffer. Lowering the Sn content suppresses the parasitic transport channel and allows universal conductance fluctuations to become directly observable, with phase-coherence lengths of 100–200 nm. Weak-localization and UCF analyses yield consistent coherence scales, indicating that mesoscopic interference survives on technologically relevant length scales in GeSn.

Beyond providing insight into the transport properties and dephasing mechanisms of electrons, this work highlights the potential of GeSn for future quantum, spintronic, and mesoscopic group-IV device concepts. As a whole, the measurements show that reliable access to Landau quantization and mesoscopic transport in nanoscale structures depends significantly on isolating the electronic transport channel from competing parallel conduction from the p-type GeSn buffer. Therefore, continued improvements in material quality to achieve low number of vacancy defects, and designing barrier layers to isolate the n-type channel may further enable the realization of low-dimensional Γ-electron systems and their comprehensive manipulation for novel applications in GeSn-based nanostructures.

# Supplementary Information

## S1. Material parameters

As mentioned in the main text, the layer stack is a GeSn:P/GeSn/Ge stack grown on Si substrates with the Ge buffer thickness of 600 nm. The details of the GeSn:P/GeSn layers are given below. Note that for each individual layer the GeSn:P/GeSn stack have the same Sn content. The extraction of the material parameters is mentioned in detail in literature[1].

**Table 1.** Overview of the layers under investigation: Sn concentration and thickness measured by Rutherford Backscattering Spectroscopy, and carrier concentration (n) obtained by Electrochemical Capacitance Voltage profiling.

| Sn content (at.%) | GeSn buffer | | GeSn:P | |
| --- | --- | --- | --- | --- |
| | thickness (nm) | p ($10^{17}$ $cm^{-3}$) 300K | thickness (nm) | n ($10^{19}$ $cm^{-3}$) 300K |
| 8.5 | 294 | 6 | 56 | 4 |
| 12 | 279 | 22 | 40 | 3.5 |
| 14 | 364 | 11 | 56 | 3 |

## S2. Fabrication Details

For the vertically confined structures, the active GeSn layer was partially removed prior to device fabrication using $Cl_2$/Ar reactive-ion etching. Hall bars follow same steps as references[2]. Nanowires and nano-Hall bars were subsequently defined by electron-beam lithography (EBL) with lateral dimensions ranging from 100 nm to 2 μm. For mesa definition nLOF2020 diluted with EBR was used as resist with dilution ratio of 1:3. Mesa isolation was performed using the same etching process as for the Hall bars, followed by passivation with a 50 nm $SiO_2$ layer deposited by PECVD. Contact windows were opened by EBL (using CSAR62.09) and wet etching in a 1% HF solution, after which Ti/Al (20/150 nm) contacts were deposited by electron-beam evaporation. The metal contacts were defined using PMMA (double layer resist of 649.04 and 679.04).

## S3. Additional data on thinned down high Sn layers

This section presents additional data on the thinned down layers as well formulas used in this section. Figure SI-1a,b show longitudinal and Hall resistance curves for the Hallbars on thinned down 14 at.% Sn sample. The frequency of the oscillations is extracted using FFT, and is used to extract the carrier concentration as follows[3]:

$$n_{2D} = \frac{f_{1/B}e}{h} , \quad n_{3D} = \frac{n_{2D}}{t}, \tag{1}$$

where, $e$ is the electron charge, $h$ is the Planck’s constant and $t$ is layer thickness which in this case is roughly 20 nm. The oscillations are extracted using over-smoothing of the resistance data to approximate the classical background. The smoothed data is then subtracted from the actual signal to isolate the Shubnikov-de Haas (SdH) oscillations. For extracting the effective mass and scattering times the Dingle equation for fitting the effective mass ($m_{\text{eff}}$) and scattering times ($\tau_{\text{q}}$) is used as follows[3]:

$$dR_{xx/xy} = A \frac{\frac{2\pi^2 k_B T m_{\text{eff}}}{e\hbar B}}{\sinh\left(\frac{2\pi^2 k_B T m_{\text{eff}}}{e\hbar B}\right)} \exp\left(-\frac{\pi B m_{\text{eff}}}{e\tau_q}\right), \tag{2}$$

where $k_{\text{B}}$ is the Boltzmann constant, $\hbar$ is the reduced Planck’s constant, $T$ is the temperature, $B$ is the magnetic field and $A$ is a fitting constant. After extracting the effective mass and the mobility from the scattering times ($\mu_{\text{q}} = e\tau_{\text{q}}/m_{\text{eff}}$), the Hall data is fitted with the two-channel model with parameters for one channel taken as the extracted values for $\Gamma$-electrons[4]. Here the Hall resistance is given by the following expression:

$$R_{xy} = \frac{1}{e} \frac{(p_1{\mu_1}^2 + p_2{\mu_2}^2) + {\mu_1}^2{\mu_2}^2(p_1 + p_2)B^2}{(|p_1|\mu_1 + |p_2|\mu_2)^2 + {\mu_1}^2{\mu_2}^2(p_1 + p_2)^2B^2} B, \tag{3}$$

where, $n_1$, $n_2$ and $\mu_1$, $\mu_2$ are the carrier concentration and mobilities of the two channels respectively. The fitting results at 2 K are shown in Fig. SI-1c with values extracted for L-electrons noted. Complimentary to the main text, the thinned down 12 at.% Sn sample also showed SdH oscillations demonstrating persistence of $\Gamma$-electrons for both samples under thinning down. The oscillations are shown in Fig. SI-1d, alongside the extracted effective mass and mobility values which are quite similar the ones in the main text. For fitting the weak-localization curves in the quasi 2D coherent regime. The Hikami-Larkin-Nagaoka formalism[5] is used to fit the magneto conductance with the reduced expression as follows:

$$\Delta G = \frac{1}{R_{xx}(B)} - \frac{1}{R_{xx}(0)}, \qquad \Delta G = \frac{e^2}{2\pi^2\hbar} \left[ \psi \left( \frac{1}{2} + \frac{\hbar}{4eBl_{\varphi}^2} \right) - \ln \left( \frac{\hbar}{4eBl_{\varphi}^2} \right) \right], \tag{4}$$

where, $l_{\varphi}$ is the phase-coherence length. The reduced expression is used in the assumption that the spin-orbit length ($l_{so}$) is infinitely long due to insignificant spin-orbit interaction for electrons in group-IV materials, as has been used before[6,7]. The fitting curves for the 12 at.% Sn and 14 at.% Sn sample are shown in Fig. SI-1e,f to obtain the values of coherence length in Fig. 2d. The fitting is done in a reduced field range up to where WL persists.

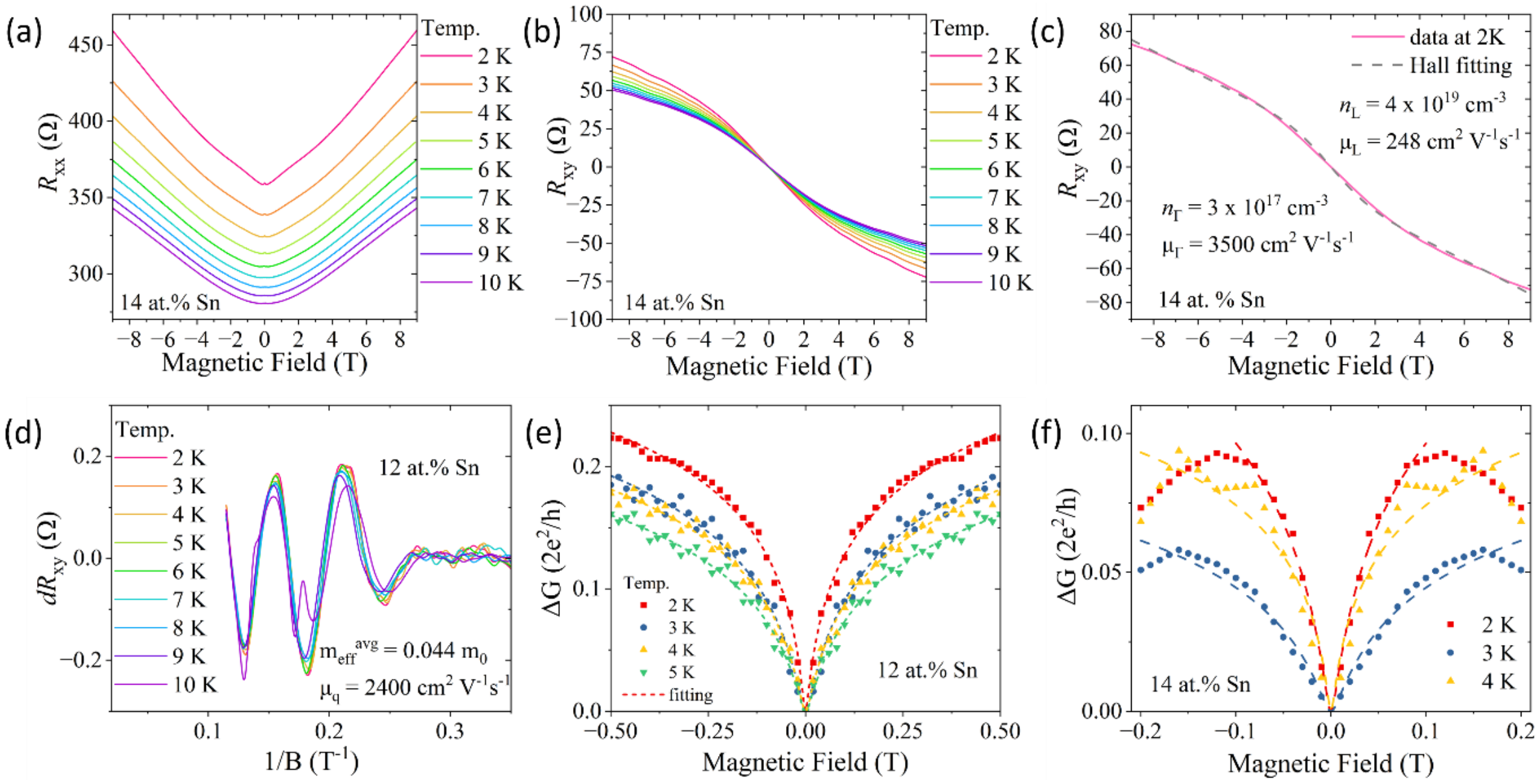

**Figure SI-1. Additional magneto-transport data for vertically thinned down layers.** (a) Longitudinal resistance ($R_{xx}$) and (b) Hall resistance ($R_{xy}$) as a function of magnetic field for the Hall bar fabricated on the thinned down 14 at.% Sn GeSn heterostructure. (c) Two-channel fitting to the Hall data at 2 K using Γ-electron parameters extracted from analysis to extract L-electron data. (d) Extracted oscillations plotted as a function of inverse magnetic field (1/B) for the thinned down 12 at.% Sn sample. The average effective mass and mobility are noted. HLN fitting curves to the magneto-conductance data showing WL for the (e) 12 at.% Sn and (f) 14 at.% Sn samples.

## S4. Additional data on p-type GeSn buffers and NW devices

For quantifying the p-type GeSn substrate conduction, simple Hall bars were fabricated on the three samples after etching the top GeSn:P layer away. The Hall bars were characterized at low temperatures and the conductance data is plotted in Fig. SI-2a for the three samples. The pink region highlights the conductance range observed for the measured nanowire devices in this work. Note that the conductance is overestimated for the n-type layer in the nanowires, as due to the high conduction in the high-Sn substrates both the n-type layer and p-type substrate are contributing to the overall conductance. Therefore, the pink region highlights the best case scenario for the n-type nanowires. As observed, only the conductance of the 8.5 at.% Sn substrate is significantly lower than the nanowire conductance, ensuring isolation of the n-type layer in the complete temperature range of 2-15 K. The 12 at.% Sn sample shows lower conduction in the p-type substrate below around 2 K, however it becomes comparable to the nanowire conduction at 5 K resulting in suppression of n-type transport in the measurements at increased temperatures as is explained in the main text. The Larmor radius ($r_L$) is calculated for the nanowire devices to verify the mass enhancement observed in the main text is not caused by the inter-scattering of electrons between the separate edges of the nanowires. The radius is estimated using the extracted carrier concentration of $\Gamma$-electrons as follows[8]:

$$k_{\mathrm{F-3D}} = (3\pi^2 n_{3D})^{1/3}, \qquad r_L = \frac{\hbar k_{\mathrm{F}}}{eB}, \tag{5}$$

where $k_{\mathrm{F}}$ is the Fermi wave-vector. The value of $B$ to calculate the Larmor radius is chosen to be 1 T as the upper limit where oscillations disappear.

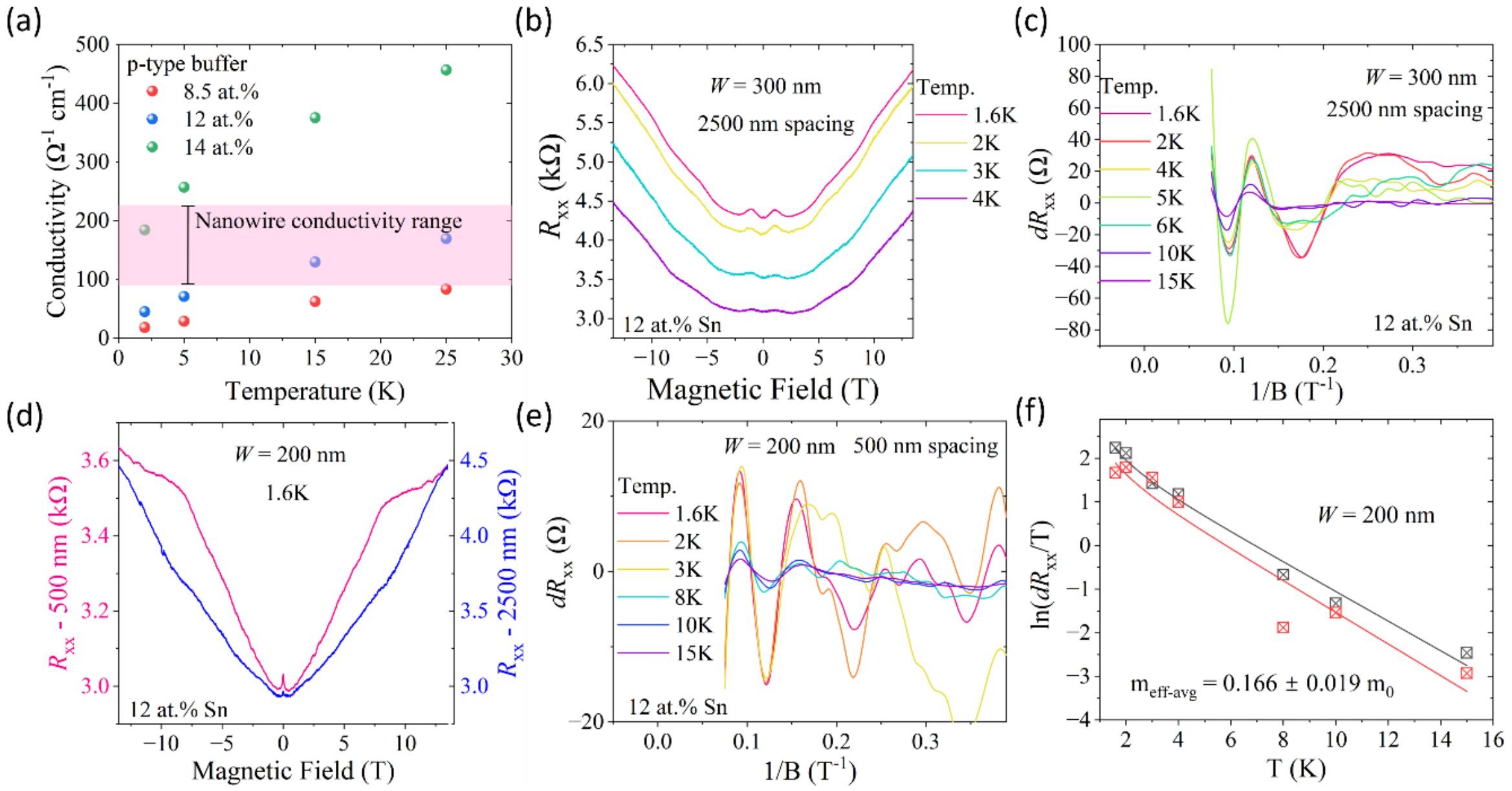

**Figure SI-2. Residual p-type buffer contribution and additional magneto-transport data for nanowire devices.** (a) Conductivity of the p-type GeSn buffers for the three samples with different Sn concentrations plotted as a function of temperature. The pink region highlights the nanowire conductivities in the measurements presented in the main text. (b) Longitudinal resistance ($R_{xx}$) as a function of magnetic field for the 300 nm wide nanowire device with contact spacing of 2500 nm fabricated on the 12 at.% Sn sample. (c) Extracted oscillations plotted as a function of inverse magnetic field (1/B) for the 300 nm nanowire device with a contact spacing of 2500 nm. (d) Longitudinal resistance ($R_{xx}$) as a function of magnetic field for the 200 nm wide nanowire device with contact spacing of 500 nm and 2500 nm fabricated on the 12 at.% Sn sample at 1.6 K. (e) Extracted oscillations plotted as a function of inverse magnetic field (1/B) for the 200 nm nanowire device with a contact spacing of 500 nm. (f) Effective mass fitting for the 200 nm nanowire device. The average effective mass is denoted with a value similar to the one obtained in the main text.

As a supplement to the main text, the Fig. SI-2b,c show resistance and SdH oscillation data for the same 300 nm nanowire device but for increased contact spacing. As can be observed the oscillations are still resolvable but become slightly noisy due to the increased substrate conduction which affects longer contact spacing more. Another device with more lateral confinement (200 nm) is also measured with resistance curves shown in Fig. SI-2d. Both WL and modulations akin to SdH oscillations (Fig. SI-2e) are observed, with the extracted effective mass value of $(0.166 \pm 0.019)\ m_0$ (Fig. SI-2f) also quite similar to the device measured in the main text. This reproducibility confirms the temperature induced suppression of the n-type transport by the p-type GeSn buffer, as well as robustness of SdH oscillations in nanoscale devices.

## S5. WL fitting for NW devices

The WL observed for the nanowire devices is fitted using the 2D HLN formalism and the fitting curves are shown in Fig. SI-3a,c for the two different nanowire dimensions, respectively. The coherence lengths obtained of around 325 nm and 300 nm are both larger than the device width indicating a quasi-1D regime which warrants fitting the WL using the expression for 1D transport as follows[9,10] :

$$\Delta G = G_0 - \frac{2Ae^2}{\hbar L}\left(\frac{1}{l_\varphi^2} - \frac{e^2B^2w^2}{3\hbar^2}\right), \tag{6}$$

where $G_0$ is the classical magneto conductance in absence of WL, $A$ is a fitting constant, $L$ is the contact spacing (500 nm in this case) and $w$ is the nanowire width. Fitting the same WL for the two nanowire devices yields a much smaller value of the coherence length of 87 nm and 141 nm for the 300 nm and 200 nm devices respectively. This indicates that the regime is not fully 1D, as although the coherence lengths obtained from the 1D formalism are the same order as the device dimensions, they are not larger than the nanowire width. It can therefore be interpreted as a transition between the quasi-2D and quasi-1D regimes in terms of phase-coherent transport for nanowire devices.

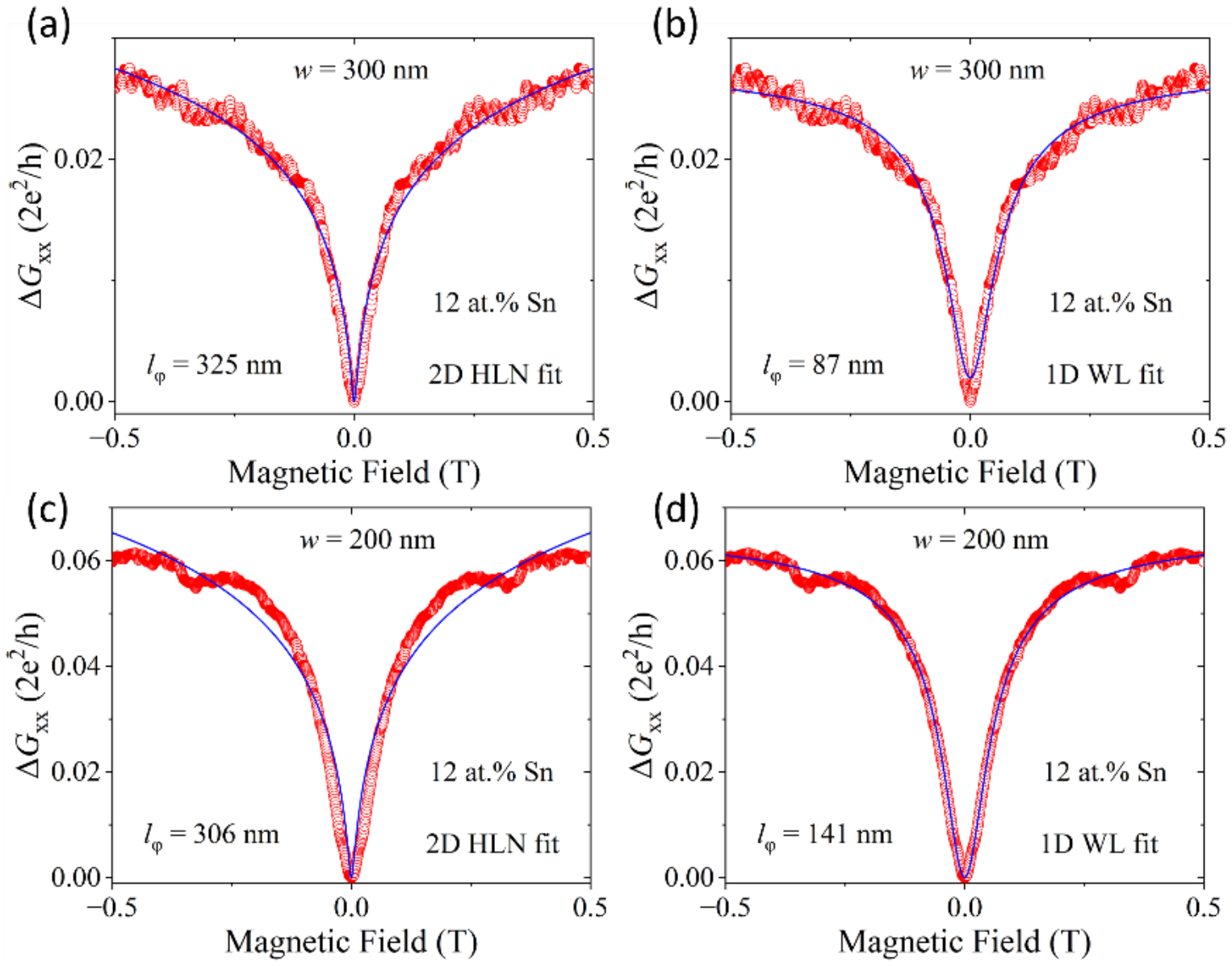

**Figure SI-3. Weak localization fitting curves for nanowire devices.** (a) HLN fitting curves to the magneto-conductance data showing WL for the 300 nm nanowire device on the 12 at.% Sn layer. (b) WL fitting using the 1D expression for the same 300 nm device. (c) HLN and (d) 1D fitting for the 200 nm nanowire device on the same 12 at.% Sn layer.

## S6. Additional data on conductance fluctuations and additional device measurements

Fig. SI-4a shows the WL fitting for the nano-Hall bar device on the 8.5% at.% Sn sample using Eq. 4 to present the results in Fig. 4e in the main text. The root-mean-square (RMS) values of the universal conductance fluctuations (UCF) ($\delta G_{rms}$) are plotted in Fig. SI-4b as a function of temperature showing a temperature decay of $T^{-0.78}$. The coherence length is calculated from the root-mean-square (rms) value as follows[11,12]:

$$\delta G_{rms} = 0.86 \frac{e^2}{h \sqrt{(2N)}}, \qquad N = \frac{LW}{l_{\varphi}^2}, \tag{7}$$

where $L$ and $W$ are the contact spacing length and width of the device, respectively. In addition to the methods presented in the main text, another way to analyze the conductance fluctuations is by extracting the critical magnetic field ($B_c$) from the auto-correlation function (ACF) of the fluctuations which is calculated as follows[13,14]:

$$F_{ACF}(\Delta B) = \langle \delta G(B + \Delta B) \delta G(B) \rangle, \qquad F(B_c) = \frac{F(0)}{2}, \qquad l_{\varphi}^2 = \frac{h}{eB_c}. \tag{8}$$

The coherence lengths extracted from this method are plotted in Fig. SI-3c with values of 100 nm similar to ones extracted from UCF in the main text, however they show a relatively insignificant temperature dependence. The basically unchanging $l_{\varphi}$ extracted from the ACF is also observed in literature[14,15] and is explained by the model used to extract the lengths not taking into account the temperature dependence of the diffusion constant and consequently the thermal length. To elaborate on this unchanging coherence length, Hall parameters are extracted from the Hall data as shown in Fig. SI-4d using a simple single-channel model[4] due to mostly L-valley conduction for the low-Sn sample.

$$\sigma = \frac{L}{R_{xx}(B=0)Wt}, \qquad n = \left(\frac{R_{\mathrm{xy}}}{B}\right)^{-1} \frac{1}{te}, \quad \mu = \frac{\sigma}{ne}, \tag{9}$$

where $\sigma$ is the conductivity, $n$ is the 3D carrier concentration and $\mu$ is the mobility. Using the carrier concentration and mobility, the mean free path ($l_{\mathrm{mfp}}$) and the diffusion constant (D) are calculated as follows[16]:

$$v_F = \frac{\hbar k_F}{m_{eff}}, \quad \tau_{⬚} = \frac{\mu m_{eff}}{e}, \quad l_{mfp} = v_F \tau_{⬚}, \quad D = \frac{v_F^2 \tau_{⬚}}{3}, \tag{10}$$

where $v_F$ is the Fermi velocity, $\tau$ is the scattering time, and $m_{eff}$ is chosen to be 0.08 m0 for the majority L-electron carriers in GeSn. In the current case, the diffusion constant is found to vary from 13 $cm^2$ $s^{-1}$ at 1.6 K to 10 $cm^2$ $s^{-1}$ at 10K (Fig. SI-4d) which can explain the slow change in the coherence length obtained from ACF. Measurements on a different device than the one in the main text on the same sample also shows conductance fluctuations as is shown in Fig. SI-4e. Extracting the coherence lengths leads to a similar range of values around 200 nm, with temperature decays following similar trends with WL showing a decay of $T^{-0.6}$ close to $T^{-0.5}$ expected for electron-electron scattering[17] whereas the ACF method yielded an identical temperature decay of $T^{-0.79}$ to the device in the main text due to additional electron-phonon scattering mechanisms becoming dominant[18].

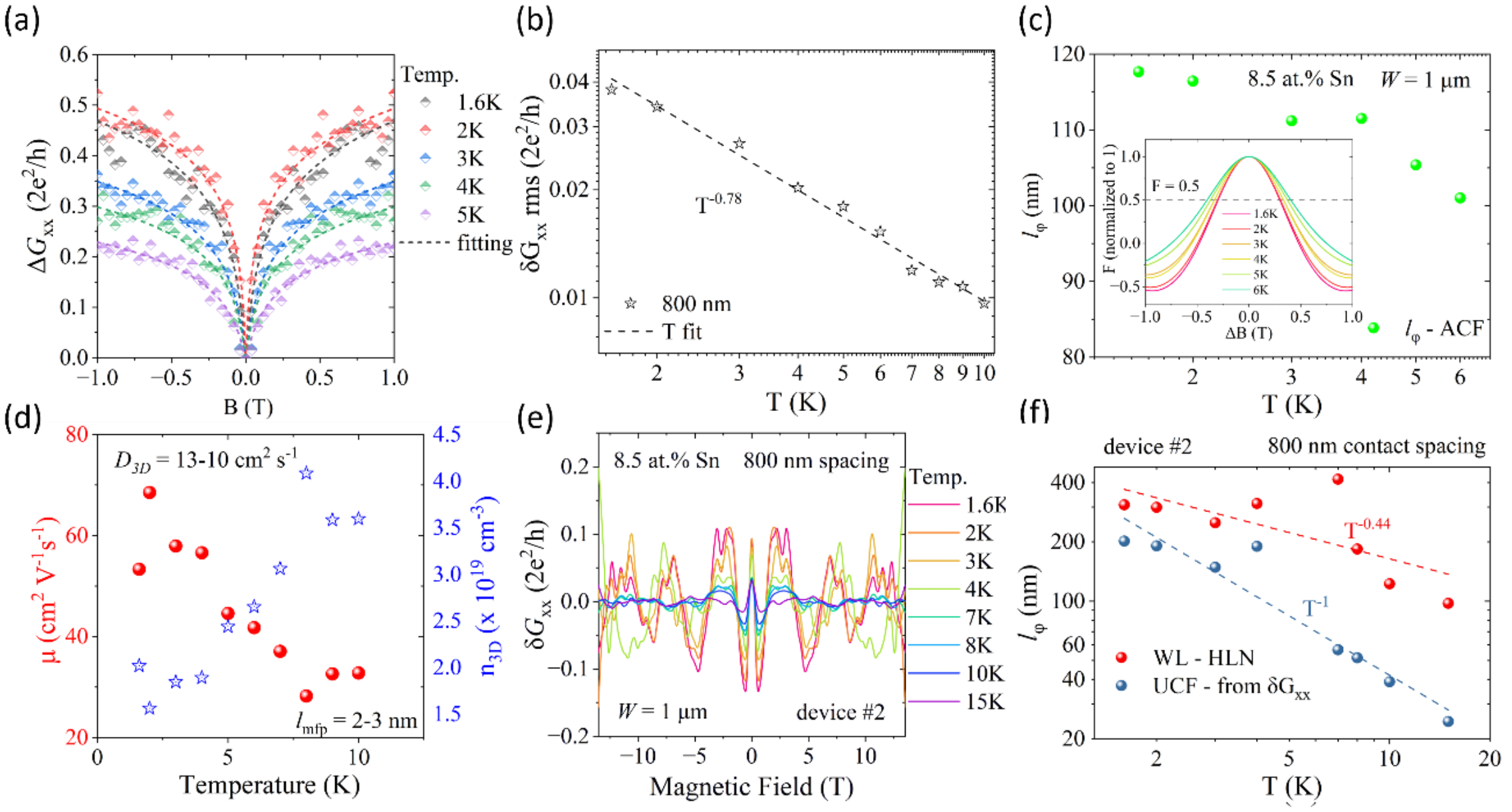

**Figure SI-4. Additional data for UCF analysis.** (a) WL fitting of the magneto-conductance using HLN formalism for the 1-μm-wide Hallbar on the 8.5 at.% Sn sample. (b) RMS value of the conductance fluctuations ($\delta G_{xx}$) as a function of temperature. Dotted line indicates linear fitting to extract temperature

dependence. (c) Coherence lengths determined from extracting the critical magnetic field ($B_c$) from the ACF (shown in inset) of the conductance fluctuations. A negligible temperature decay is observed. (d) Mobility and carrier concentration for the 1-μm-wide Hallbar device extracted using standard Hall data. Extracted thermal length and mean-free-path denoted. (e) Background-subtracted conductance fluctuations ($\delta G_{xx}$) for a different 1-μm-wide Hallbar device on the same 8.5 at.% Sn sample, revealing a reproducible UCF pattern with an average amplitude of 0.01 $e^2/h$. (f) Phase-coherence length, $l_\varphi$ as a function of temperature extracted from WL and UCF analyses for the second device with similar trends observed.